\documentclass[aps,prl,reprint,superscriptaddress,amsmath,amssymb,longbibliography]{revtex4-2}
\usepackage{graphicx,bm,mathtools}

\usepackage{amsmath,amsbsy,amssymb,scalefnt}
\usepackage{float} 
\usepackage{lipsum} 
\usepackage{verbatim}
\usepackage{bm}
\usepackage{epstopdf}
\usepackage{textcomp}
\usepackage{soul}
\usepackage{mathtools}
\usepackage[colorlinks=true,citecolor=blue,linkcolor=blue,urlcolor=blue]{hyperref}
\usepackage{comment}
\usepackage{fancyhdr}
\usepackage[normalem]{ulem}
\usepackage[dvipsnames]{xcolor}

\begin{document}
\title{Spectroscopic signature of $4\pi$-periodicity \\in Quantum Spin Hall topological Josephson junctions}
\author{Andrea Richaud}\affiliation{Departament de F\'isica, Universitat Polit\`ecnica de Catalunya, Campus Nord B4-B5, E-08034 Barcelona, Spain}
\author{Edoardo Latini}\email[Corresponding Author: ]{edoardo.latini@polito.it}
\author{Fabrizio Dolcini}\affiliation{Dipartimento di Scienza Applicata e Tecnologia del Politecnico di Torino, I-10129 Torino, Italy}
\author{Alessandro Crippa}\affiliation{Istituto Nanoscienze-CNR, NEST-SNS, Piazza San Silvestro 12, 56127 Pisa, Italy}
\author{Fausto Rossi}\affiliation{Dipartimento di Scienza Applicata e Tecnologia del Politecnico di Torino, I-10129 Torino, Italy}
\date{\today}
\begin{abstract}
Topological Josephson junctions exhibit an anomalous $4\pi$-periodicity in the superconducting phase associated with fermion-parity conservation. However, missing Shapiro steps in the Josephson current, although compatible with
such an effect, might also have a nontopological origin. Here, we investigate a microwave-spectroscopy approach to observe a genuinely topological $4\pi$-periodicity, based on transitions between Andreev bound states in a Quantum Spin Hall topological Josephson junction. By exploiting the electric dipole transitions induced in the Andreev states by magnetic doping, we predict that fermion-parity conservation causes a $4\pi$-periodic microwave response, characterized by coherent Rabi oscillations restricted to specific phase intervals, alternating with intervals of no signal. We propose an implementation based on a quantum electrodynamics architecture and establish an alternative route to probing anomalous Josephson periodicity.

\end{abstract}
\maketitle

\emph{Introduction.}
Symmetry-protected topological phases of matter have emerged as a milestone in condensed matter physics, providing a robust conceptual framework to explain phenomena that are immune to local perturbations~\cite{Hasan_2010,Senthil_2015}, and opening up a broad spectrum of applications in quantum technologies~\cite{Gilbert_2021,Kai_2022,Feng_2023}. In particular, topological superconductors~\cite{Zhang-review_2011,Sato_2017} are predicted to host Majorana zero modes~\cite{Sato_2016}, i.e. quasiparticle excitations with non-Abelian properties that may have a huge impact in topologically protected quantum information ~\cite{Alicea_2012,alicea_prx_2016,Zhang_2018}.

In a topological Josephson junction (JJ) the Andreev bound state (ABS) spectrum exhibits a robust zero-energy crossing at $\phi=\pi$, where $\phi$ denotes the superconducting phase across the junction. Owing to the different fermion parity of the ABSs, their crossing is protected and they acquire an anomalous $4\pi$-periodicity in $\phi$~\cite{Yakovenko_2003,Fu_2009,Beenakker_2013}, in striking contrast with the conventional $2\pi$-periodicity of nontopological JJs. 
So far, the most widespread approach to discern topological JJs has relied on fractional Josephson effect inferred from transport measurements. Indeed, the ABS anomalous periodicity gives rise to a $4\pi$-periodic current-phase relation (CPR), which causes Shapiro steps under a microwave irradiation with frequency $\nu$ to be missing at odd multiples of $h \nu/2{\rm e}$~\cite{Wiedenmann_2016}, where $h$ is the Planck constant and ${\rm e}$ the electron charge. However, such feature can also have nontopological origins, as Landau-Zener transitions in highly transparent junctions~\cite{Dartiailh_2021}, circuit-induced period doubling~\cite{Liu_2025}, or overheating effects~\cite{Stolyarov_2026}. 
Furthermore, quasiparticle poisoning (QP) might violate the fermion parity conservation~\cite{Svetogorov_2022}, hindering the observation of the anomalous periodicity over long measurement times.

\begin{figure}[h!]
\centering
 \includegraphics[width=\linewidth]{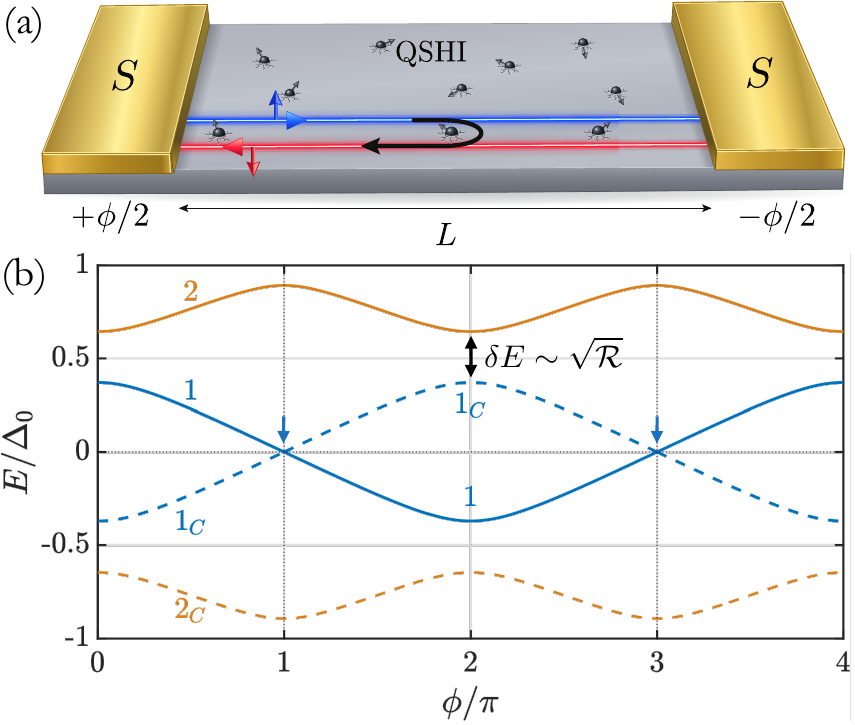}
\caption{Proposed junction layout and Andreev spectrum. (a) Schematic of the considered JJ, formed by two superconducting contacts (S), juxtaposed to a QSHI with length $L$. Red and blue lines represent the counterpropagating helical edge modes with opposite spin projections. Doping with magnetic impurities (black spheres) induces backscattering. (b) Andreev spectrum for $\lambda=2$, $\mu_0=0.5$, and $x_0=L/6$. Particle--hole conjugate levels share the same color. The lowest ABS (solid blue line) exhibits zero-energy crossings with its conjugate (dashed blue state) at $\phi=\pi$ and $3\pi$, as protected by fermion-parity conservation (blue arrows). The magnetic doping opens anticrossings at multiples of $2\pi$.}
\label{fig1:ABS_spectrum_vs_phi}
\end{figure}

The present work proposes a paradigm shift. Inspired by experiments on Andreev spin qubits~\cite{Hays_2020, Hays_2021, Pita-Vidal_2023}, our probing scheme of the $4\pi$-periodicity relies on sequential microwave manipulation of specific ABSs and dispersive state population readout within the characteristic times of quasiparticle poisoning. 
Specifically, we examine a topological JJ based on the helical edge states of a quantum spin Hall insulator (QSHI)~\cite{Bernevig_2006,Molenkamp-Zhang_review,Zhang-review_2011,Ando_2013}. This state of matter has been observed in several material platforms, including HgTe/CdTe quantum wells~\cite{Molenkamp_2007,Brune_2010}, InAs/GaSb bilayers~\cite{Knez_2011,Knez_2015}, Bi bilayers~\cite{Yazdani_2014,Li_book_2019}. Notably, the presence of magnetic doping, experimentally achieved in HgTe/CdTe quantum wells~\cite{Molenkamp_2021,Molenkamp_2024} and in Bi bilayers~\cite{Yazdani_2020}, has recently been predicted to enable electric-dipole transitions between ABSs~\cite{Latini_2026}, i.e. the precondition to probe the energy spectrum and identify its topological signatures with sub-$\mu$eV resolution.
Here, we investigate the dynamics induced by a resonant microwave drive on the ABSs and predict the transition probability to be $4\pi$-periodic in $\phi$. 
As a consequence, upon fermion parity conservation, microwave modulation promotes transitions only in specific ranges of $\phi$, where Rabi oscillations appear, alternated by regions of $\phi$ with forbidden transitions.

\emph{Model.}
The JJ we investigate is illustrated in Fig.~\ref{fig1:ABS_spectrum_vs_phi}(a). Two $s$-wave superconducting contacts, characterized by a phase difference $\phi$, proximitize the helical edge states of the QSHI, giving rise to Andreev bound states within a weak link of length $L$. The system Hamiltonian reads $\mathcal{H}_0=(1/2)\int \Psi^\dagger H_{\mathrm{BdG}} \Psi\, dx$, where $\Psi=(\psi_\uparrow,\psi_\downarrow,\psi_\downarrow^\dagger,-\psi_\uparrow^\dagger)^T$ is the Nambu field basis, and
\begin{equation}
\label{eq:HBdG}
H_{\mathrm{BdG}} =
v_F p_x \tau_z\otimes \sigma_z
-\mu\tau_z \otimes \sigma_0
+H_{M} 
+H_{SC} 
\end{equation}
is the Bogoliubov--de Gennes (BdG) Hamiltonian~\cite{Latini_2026}. Here, the first term describes the helical edge states, where $p_x=-i\hbar\partial_x$, $v_F$ is the Fermi velocity and $z$ the natural spin quantization axis, while $\boldsymbol{\sigma}$ and $\boldsymbol{\tau}$ denote the Pauli matrices in spin and Nambu space, respectively. The second term accounts for the chemical potential $\mu$, while $H_{M} =\tau_0 \otimes (\mathbf{m}(x)\cdot\boldsymbol{\sigma})$ describes the presence of static magnetic impurities, depicted as black spheres in Fig.~\ref{fig1:ABS_spectrum_vs_phi}(a). Finally, the last term in Eq.~(\ref{eq:HBdG}), 
$H_{SC}=(\mathrm{Re}\Delta(x)\, \tau_x -\mathrm{Im}\Delta(x)\,\tau_y)\otimes \sigma_0$, accounts for the induced superconducting pairing $\Delta(x)$, which has a magnitude $\Delta_0$ and phases $\pm\phi/2$ in the left and right proximitized regions, respectively, while it is assumed to vanish in the normal region. The parameter $\lambda=L\Delta_0/(\hbar v_F)$ identifies the ratio of the JJ length to the superconducting coherence length.
By expanding the Nambu field as
$
 {\Psi}\left(x\right) = \sum_{i} \Phi_i\left(x\right) {\gamma}^{}_i\left(E_i\right) $, with~$\Phi_i$ denoting the complete set of BdG eigenfunctions, 
$H_{\rm BdG}\,\Phi_i\left(x\right) =E_i\,\Phi_i\left(x\right)$, and $\gamma_i$ the Bogoliubov quasiparticle operators, the Hamiltonian $\mathcal{H}_0$ acquires the diagonal form $\mathcal{H}_0 = (1/2)\sum_{i} E_i\left(\phi\right) \, {\gamma}^\dagger_i {\gamma}^{}_i$. The intrinsic charge Conjugation (C) symmetry of the BdG formalism is encoded in the property that, for any solution $\Phi_i$ with energy $E_i$, the transformation $\Phi_i \rightarrow \Phi_{i_C} \doteq (\tau_y \otimes \sigma_y) \Phi_i^*$ returns a solution $\Phi_{i_C}$ with energy $E_{i_C}=-E_i$. This implies that the BdG spectrum features conjugated pairs $(E_i(\phi),-E_i(\phi))$, shown in Fig.~\ref{fig1:ABS_spectrum_vs_phi}(b), and that the quasiparticle operators fulfill $\gamma^{}_i(E_i) =\gamma^\dagger_{i_C}(-E_i)$, i.e. positive and negative ABS do not represent physically distinct states.
 
Moreover, due to the helical nature of the QSHI edge states, only one spin orientation for each propagation direction is present and the ABS at a given $\phi$ are non degenerate. As a consequence, the two conjugated partner states $(1,1_C)$ associated to the lowest ABS, depicted by the solid and dashed blue curves in Fig.~\ref{fig1:ABS_spectrum_vs_phi}(b), are characterized by different fermion parity. As is well known~\cite{Yakovenko_2003,Fu_2009,Beenakker_2013}, their zero energy crossings occurring at odd multiples of $\pi$, highlighted by blue arrows in Fig.~\ref{fig1:ABS_spectrum_vs_phi}(b), are topologically protected. The states $(1,1_C)$ exhibit an anomalous $4\pi$-periodicity, which is a signature of the topological JJ. By contrast, the other ABSs, such as $(2,2_C)$, show the conventional $2\pi$-periodicity.

Differently from JJs realized with narrow nanowires ~\cite{Kouwenhoven_natcomm_2017,Bouchiat_2019}, in QSHI-based JJs the two opposite edges are separated by a distance $W$ of several microns ~\cite{Yacoby_2013,Bocquillon_2017,Molenkamp_2024}, which strongly suppresses the inter-edge hybridization that could open a gap at the zero-energy crossings. Also, the linear spectrum of helical states, which does not allow confinement, hinders the emergence of spurious quasi-Majorana bound states~\cite{wimmer_2019}. The zero-energy ABS topological crossings are robust to magnetic disorder, which cannot alter the fermion number. Yet, magnetic doping does lead to three crucial effects. First, the magnetic moment $\mathbf{m}(x)$ components orthogonal to the natural spin quantization direction $z$ of edge states lead to backscattering, causing a nonvanishing normal reflection coefficient $\mathcal{R}$ of the helical edge states [black arrow in Fig.~\ref{fig1:ABS_spectrum_vs_phi}(a)]. Second, magnetic disorder opens a gap $\delta E$ in the ABS spectrum, at {\it finite energy}, for $\phi$ equal to multiples of $2\pi$, as can be inspected from Fig.~\ref{fig1:ABS_spectrum_vs_phi}(b). For weak magnetic backscattering ($\mathcal{R} \ll 1$), the energy splitting $\delta E=E_2(2\pi)-E_{1_C}(2\pi)$ between the two ABSs scales as $\delta E\propto\sqrt{\mathcal{R}}$, indicating that even weak dilute magnetic doping can produce an appreciable level separation. This is important to avoid Landau-Zener transitions when the phase $\phi$ is ramped~\cite{Nori_2010}, as detailed in the End Matter. The third effect of the magnetic doping is to modify the spin orientation of the helical states by backscattering processes, thereby leading to the emergence of non-vanishing electric dipole transitions between the ABS, which would be otherwise forbidden by helical selection rules~\cite{Latini_2026}.

\begin{figure}[h!]
\centering
\includegraphics[width=\linewidth]{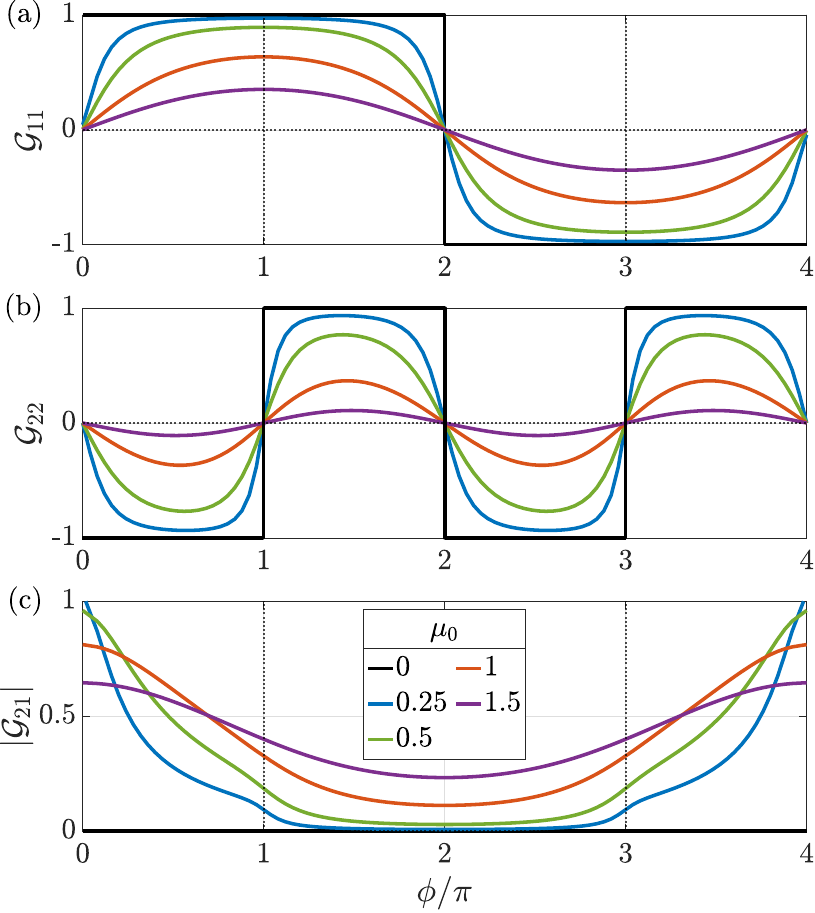}
\caption{
Phase dependence of the dimensionless integrated current-matrix elements
(a) $\mathcal G_{11}$,
(b) $\mathcal G_{22}$, and
(c) $|\mathcal G_{21}|$
for different magnetic barrier strengths $\mu_0$, with $\lambda=2$ and $x_0=L/6$.
The diagonal elements exhibit $4\pi$- and $2\pi$-periodic behavior, respectively, while the off-diagonal coupling $|\mathcal G_{21}|$ is activated by magnetic scattering and is $4\pi$ periodic.}
\label{fig2:G11_G22_G12}
\end{figure}

\emph{Microwave coupling.}
Let us now consider the coupling of the JJ to a microwave radiation, by adding to the system Hamiltonian $\mathcal{H}_0$ a term $\mathcal{H}^\prime=- \int \mathrm{d}x\, A(x,t) \mathcal{J}\left(x\right)$, where $\mathcal{J}(x)= \mathrm{e}\,v_F \Psi^\dagger(x) \Sigma_z \Psi^{}(x)/2$ is the current operator, with $\Sigma_z=\tau_0\otimes\sigma_z$. Since the junction length $L\lesssim 1\,\mu\mathrm{m}$ is much smaller than the microwave wavelength ($\lambda_{\mathrm{mw}} \gg 1\,\mathrm{mm}$), the vector potential can be taken as spatially uniform, $A(x,t)\simeq A(t)$. In terms of the Bogoliubov quasiparticle operators $\gamma_i$, the coupling Hamiltonian reads~\cite{Latini_2026}
\begin{equation}
\label{eq:Hprime_compact}
\mathcal H'(t)=
-\frac{{\rm e} v_F A(t)}{2}
\sum_{i,j}
\mathcal G_{ij}(\phi)\,
\gamma_i^\dagger\gamma_j\quad,
\end{equation}
where the indices $i,j$ run over both positive- and negative-energy BdG eigenstates. 
The dimensionless coefficients 
\begin{equation}
\label{eq:Gij}
\mathcal G_{ij}(\phi)=
\int dx\,
\Phi_i^\dagger(x,\phi)
\Sigma_z
\Phi_j(x,\phi) 
\end{equation}
are the spatially integrated matrix entries of the current operator between the BdG eigenfunctions $\Phi_i$, in units of ${\rm e} v_F$.
The diagonal entries $(i=j)$ characterize the current carried by the $i$-th ABS and hence its contribution to Josephson transport~\cite{Beenakker_2013}, whereas the off-diagonal entries $(i \neq j)$ govern microwave-induced transitions, and are related to the electric-dipole coefficients~\cite{Latini_2026}. The effect of the magnetic doping on the coefficients (\ref{eq:Gij}) can be demonstrated by considering the illustrative example of a narrow magnetic barrier of width $L_m\ll L$, centered at a location $x_0$ in the weak link, and characterized by a transverse magnetization $\mathbf{m}(x)=m_\perp(x)\hat{\mathbf{x}}$ and by a dimensionless strength $\mu_0=m_\perp L_m/(\hbar v_F)$, leading to a normal reflection coefficient $\mathcal{R} =\tanh^2\mu_0$~\cite{Latini_2026}. Panels (a) and (b) of Fig.~\ref{fig2:G11_G22_G12} display the $\phi$-dependence of $\mathcal G_{11}$ and $\mathcal G_{22}$, which exhibits a $4\pi$- and $2\pi$-periodicity, respectively. The magnitude $|\mathcal G_{21}|$ of the ABS coupling is shown in Fig.~\ref{fig2:G11_G22_G12}(c) and exhibits a clear $4\pi$-periodic phase dependence. 
Notably, $|\mathcal G_{21}|$ is non-vanishing only for $\mu_0 \neq 0$, showing the crucial role of the magnetic doping.
The same $4\pi$-periodicity is featured also by the coupling $|\mathcal G_{2\,1_C}|$, associated with transitions involving the charge-conjugated partner state~$1_C$.
The allowed transitions are ultimately determined by the state preparation and the fermion parity conservation, as we shall show below.

\emph{Linear response to the microwave.} Insightful information about the effects of the microwave coupling in Eq.~(\ref{eq:Hprime_compact}) can be gained from linear-response. For a weak excitation, this is fully described by a set of time-dependent scattering rates $\mathcal{W}^\pm_{ij}$ associated with the generic inter-ABS transition $j \to i$ induced by photon absorption ($-$) or emission ($+$), expressed via a generalized Fermi golden rule accounting for the finite excitation duration~\cite{Rossi_2011}. The explicit expression of $\mathcal{W}^\pm_{ij}$ depends on the time profile of $A(t)$ in Eq.~(\ref{eq:Hprime_compact}). The ABS populations $f_i :=\langle \gamma^\dagger_i \gamma^{}_i\rangle$ vary on a timescale much longer than the duration of the excitation pulse. As a result, the transition probability from the occupied state $j$ to the empty state $i$ accounting for the overall effect of the electromagnetic excitation with frequency $\omega$ is 
$\mathcal{P}^\pm_{ij}\left(\omega,\phi\right) = \int_{-\infty}^{+\infty}\,\mathcal{W}^\pm_{ij}\left(\omega,\phi,t\right)\,dt $. The absorption spectrum, i.e., the net number of absorbed photons~\cite{HaugKoch_2009,Rossi_2011},
\begin{equation}
\label{eq:n}
n_{\rm abs}(\omega,\phi) = \frac{1}{2} \sum_{i,j}
\mathcal{P}^-_{ij}(\omega,\phi) \left[f_j(\phi)-f_i(\phi)\right]\quad,
\end{equation}
is determined by the photon absorption transition probabilities $\mathcal{P}^-_{ij}$ and also by the pre-excitation ABS populations.
For instance, for a Gaussian excitation pulse with central frequency $\omega$ one finds 
\begin{equation}
\label{eq:calP}
\displaystyle \mathcal{P}^\pm_{ij}\left(\omega,\phi\right) = K\,\left|\mathcal{G}_{ij}\left(\phi\right)\right|^2\, \exp\left[-\frac{(E_i\left(\phi\right)-E_j\left(\phi\right) \pm \hbar\omega)^2}{2 \Delta E^2}\right], \! \! \!
 \end{equation}
where $K$ is a dimensionless coupling constant determined by the intensity and duration of the electromagnetic pulse, while the last term on the right-hand side of Eq.~(\ref{eq:calP}) accounts for energy conservation within a spectral broadening $\Delta E$ induced by the finite duration of the Gaussian pulse. 
Indeed, for an energy broadening much smaller than the typical inter-ABS energy splitting, $\Delta E \ll \Delta_0$, such term leads to the customary $\delta\left(E_i\left(\phi\right)-E_j\left(\phi\right) \pm \hbar\omega\right)$.

\begin{figure}[h!]
 \centering
 \includegraphics[width=\linewidth]{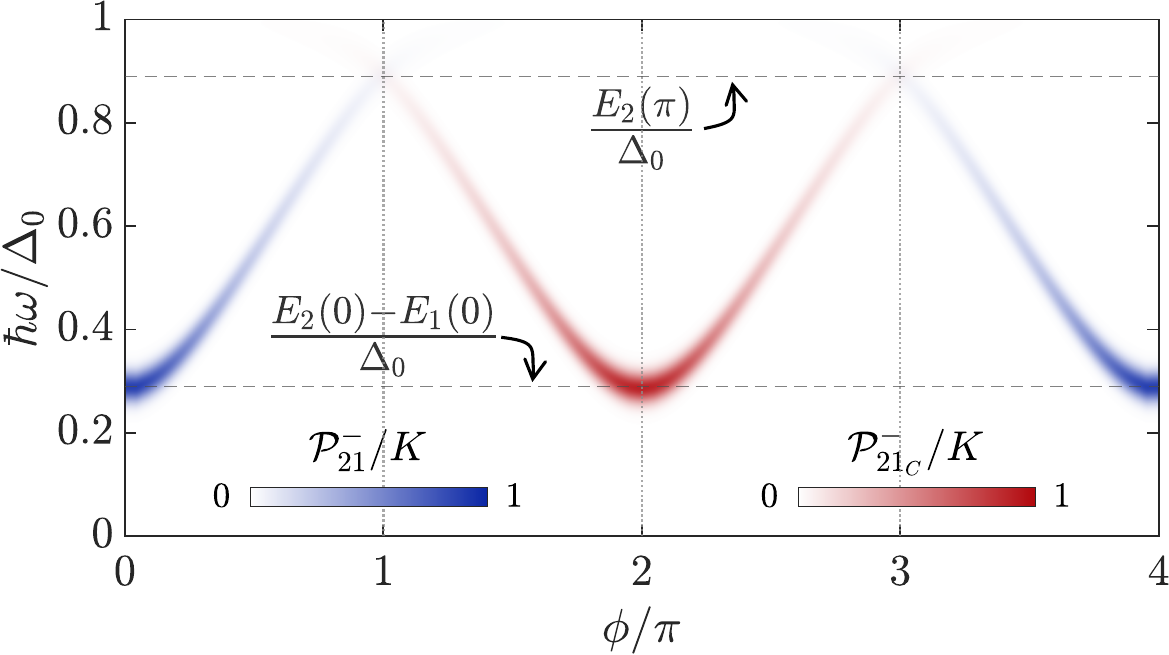}
 \caption{Density maps of the dimensionless transition probabilities $\mathcal{P}^{-}_{21}/K$ (blue) and $\mathcal{P}^{-}_{2\,1_C}/K$ (red), corresponding to $1\to2$ and $1_C\to2$, respectively, as functions of $\phi$ and the microwave photon energy $\hbar\omega/\Delta_0$. The resonance energies are $E_2-E_1$ and $E_2-E_{1_C}=E_2+E_1$, while their spectral weights are governed by $|\mathcal{G}_{21}|^2$ and $|\mathcal{G}_{2\,1_C}|^2$ [see Eq.~(\ref{eq:calP})]. The maps do not include population factors. Junction parameters are the same as in Fig.~\ref{fig2:G11_G22_G12}, with $\mu_0=0.5$ and $\Delta E/\Delta_0 = 0.02$.}
\label{fig3:Transition_probabilities_color_map}
\end{figure}

For a JJ with two ABSs (see Fig.~\ref{fig1:ABS_spectrum_vs_phi}), Eq.~(\ref{eq:calP}) implies that the only two physically distinct absorption processes correspond to the inter-ABS transitions $1 \to 2$ and $1_C \to 2$ (see End Matter for details). Their transition probabilities $\mathcal{P}^-_{21}$ and $\mathcal{P}^-_{2 1_C}$ are shown in Fig.~\ref{fig3:Transition_probabilities_color_map}, with blue and red color maps, respectively.
Let us assume, e.g., that at $\phi=0$ the JJ is in its ground state. Then, if~$\phi$ is ramped faster than the QP time $\tau_{\rm QP}$, thereby preventing parity-relaxation, the populations of the ABS levels 1 and 2 [see Fig.~\ref{fig1:ABS_spectrum_vs_phi}(b)] remain frozen to $f_1=f_2=0$. 
Hence, using $f_{1_C}=1-f_1$, Eq.~(\ref{eq:n}) reduces to
\begin{equation}\label{eq:n-bis}
n_{\rm abs}\left(\omega,\phi\right) =
\mathcal{P}^-_{2\,1_C}\left(\omega,\phi\right) 
\end{equation}
and is depicted by the red curve in Fig.~\ref{fig3:Transition_probabilities_color_map}.

\begin{figure}[h!]
\centering
\includegraphics[width=\linewidth]{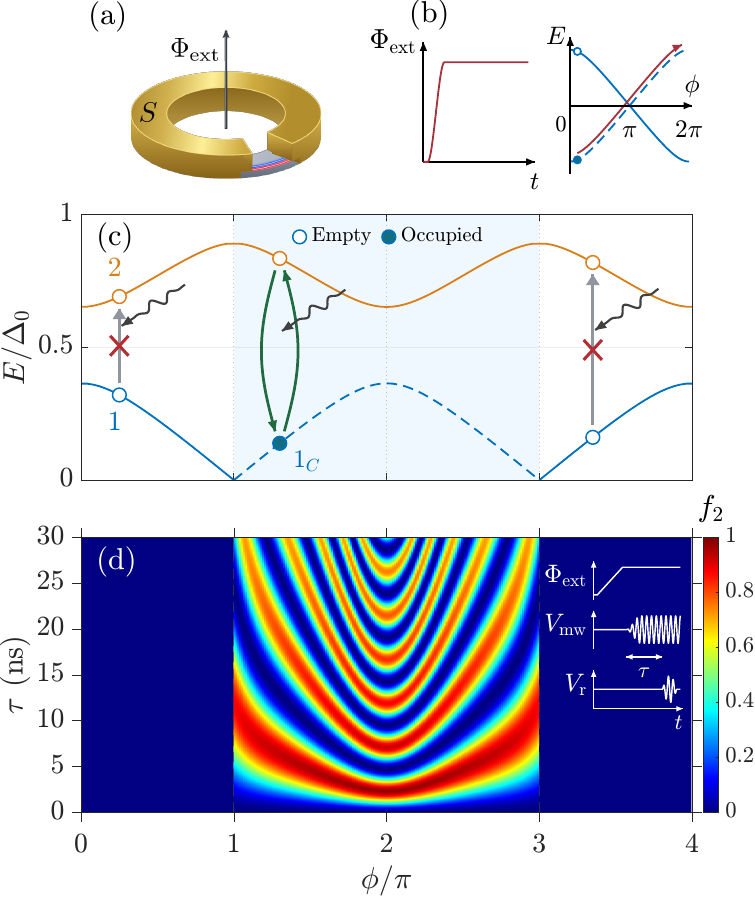}
\caption{(a) Sketch of the flux-controlled superconducting loop containing the JJ. (b) Flux pulse to apply the desired phase bias. The pulse transfers a quasiparticle (filled dot) from negative to positive energy when $\phi>\pi$ and preserves the parity. (c) Allowed and forbidden microwave-induced transitions across a $4\pi$-period, assuming parity conservation. ABS 2 can be populated by resonant driving only for $\pi<\phi<3\pi$, where state populations permit the transitions. (d) Time evolution of the ABS $2$ population, $f_2(\phi,\tau)$, under resonant microwave modulation. Rabi oscillations include energy relaxation and decoherence times $T_1=100\,\mathrm{ns}$ and $T_2=50\,\mathrm{ns}$, respectively. Inset: sequence of flux pulse $\Phi_\mathrm{ext}(t)$, followed by a microwave drive $V_{\mathrm{mw}}(t)$ and a readout tone $V_{\mathrm{r}}(t)$ delayed by $\tau$. Junction parameters are those of Fig.~\ref{fig3:Transition_probabilities_color_map}.}
\label{fig4:RabiOscillations}
\end{figure}

\emph{Coherent dynamics.}
To meet the experimental conditions for measuring Rabi oscillations, one needs to go beyond the linear response regime. 
To this purpose, we have performed fully quantum-mechanical simulations based on a numerical solution of the density-matrix equation including relaxation and decoherence (see End Matter). Specifically, for each value of $\phi$, the continuous-wave excitation is resonant with the corresponding inter-level energy splitting: $\hbar\omega = E_2 - \left|E_1\right|$. The phase~$\phi$ can be ramped in a suitable setup geometry [Fig.~\ref{fig4:RabiOscillations}(a),(b)]. 
Assuming initial values $f_1=f_2=0$ at $\phi=0$ [Fig.~\ref{fig4:RabiOscillations}(c)], the ABS 2 population $f_2$ is shown in Fig.~\ref{fig4:RabiOscillations}(d) as a function of~$\phi$ and drive duration $\tau$. Rabi oscillations with a phase-dependent Rabi frequency proportional to $|\mathcal{G}_{21_C}|$ clearly emerge in the interval $\pi<\phi<3\pi$, while they are absent outside. If, at $\phi=0$, one has $f_1=1$ instead, the $\phi$-ranges where Rabi oscillations appear and vanish are interchanged, but the effect is still present. 
Importantly, for $\omega<E_2(\pi)/\hbar$ no transition occurs either for $0<\phi<\pi$ or for $3\pi<\phi<4\pi$, since no positive ABS is occupied, as shown in Fig.~\ref{fig4:RabiOscillations}(c) and clearly appears in Fig.~\ref{fig4:RabiOscillations}(d).
Note that, if the JJ were not topological because of a gap opened at $\phi=\pi,3\pi$, Rabi oscillations would be either absent or present over the {\it entire} $4\pi$-range.

\emph{Experimental proposal.}
Finally, we propose an experimental procedure to verify the topological signatures discussed above. A thick superconducting loop embedding the magnetically doped QSHI imposes the phase bias $\phi$ via an external magnetic flux $\Phi_{\mathrm{ext}}$ [Fig.~\ref{fig4:RabiOscillations}(a)]: $\phi = 2\pi \Phi_{\mathrm{ext}}/\Phi_0$, where $\Phi_0=h/2\mathrm{e}$. Preparation, coherent manipulation and occupancy readout of the ABSs can be accomplished by a circuit quantum electrodynamics architecture similar to the ones for Andreev qubits~\cite{Janvier_2015coherent,Tosi_2019, Hays_2020, Hays_2021, Pita-Vidal_2023,Wesdorp_2024,Hinderling_2024}. The initial step of the protocol, preparation, is a flux pulse applied by an inductively-coupled coplanar line, to reach the desired phase value [Fig.~\ref{fig4:RabiOscillations}(b)]. Within $\tau_{\rm QP}$, pulsing $\phi$ beyond $\pi$ induces the occupation of the ABS $1_C$ at positive energy non-adiabatically. In the second step, 
resonant microwave modulation drives electric-dipole transitions between positive ABSs. The final step consists in a readout tone applied to a planar superconducting resonator inductively coupled to the ring. The resonance dispersive shift reveals changes in the level populations, thereby yielding state readout.
The repetition of this sequence for different flux pulse amplitudes implements a typical two-tone microwave spectroscopy experiment, which maps out the ABS spectrum only for $\pi<\phi<3\pi$ in our device [Fig.~\ref{fig4:RabiOscillations}(c)]. 

The transition frequencies between ABSs must lie within the experimentally accessible microwave band, typically limited to $\simeq 20$\,GHz, corresponding to an energy range compatible with the induced energy gap $\Delta_0$ reported in HgTe-based Josephson junctions ~\cite{Wiedenmann_2016,Bocquillon_2017}.
The choice of loop material should also ensure a sufficiently short coherence length to decouple opposite QSHI edges, and ideally induce a hard gap to suppress QP of the subgap states~\cite{Gul_2017hard,Feng_2025long}. To this purpose, on-chip quasiparticle traps and tailored superconducting film thickness, together with optimized shielding and thermalization, have extended bound-state QP times beyond milliseconds~\cite{Higginbotham_2015, BismuthNanoring_2023,Fatemi_prappl_2025, LPK_2026_parityreadout, Microsoft_tetron_2026}, making our protocol feasible with current control and readout electronics.

\emph{Conclusions.} 
We have proposed a microwave-based approach to probe the anomalous $4\pi$-periodicity in topological JJs, exploiting electric-dipole transitions between ABSs enabled by magnetic doping. Starting from the ground state at $\phi=0$, a phase ramp produces an occupied positive-energy state for $\pi<\phi<3\pi$, allowing inter-ABS microwave absorption only within this interval of the $4\pi$ period. Importantly, our simulations predict coherent Rabi oscillations under resonant microwave driving exclusively within this phase interval, providing a distinct dynamical signature of the anomalous periodicity. We have also proposed a flux-controlled protocol to prepare the required populations and to detect microwave-induced population changes through dispersive readout. 
As compared to conventional transport-based schemes, our proposal introduces a conceptually distinct approach.
Indeed, while the Josephson current and its CPR are determined by the {\it diagonal} entries of the current operator, the approach proposed here relies on the transitions between ABSs induced by a microwave coupling, which are determined by the {\it off-diagonal} entries of the current instead. In other words, while in measurements based on the inverse {\it ac} Josephson effect only the CPR matters, the present approach reveals the $4\pi$-periodicity by harnessing the quantum discreteness of the ABSs of the weak link. 
Moreover, the superconducting phase is not locked to the microwave radiation as in Shapiro step experiments. Rather, it can be modulated {\it independently} in time, enabling one to avoid spurious Landau-Zener transitions~\cite{Nori_2010} or to unveil a non-ideal finite gap.
Finally, the radiation is applied for relatively short pulses, suppressing the risk of Joule heating occurring in transport approaches. 
These features are promising to yield an unambiguous $4\pi$-periodicity of topological origin, opening a viable route for the probing of topological JJs. 

\emph{Acknowledgments.} A.R. received funding from ``La Caixa'' Foundation through the Junior Leader Fellowship LCF/BQ/PR25/12110014, and acknowledges further financial support by the Spanish Ministerio de Ciencia, Innovaci\'on y Universidades (grant PID2023-147469NB-C21, financed by MICIU/AEI/10.13039/501100011033 and FEDER-EU). E.L., F.D., and F.R. greatly acknowledge financial support from the TOPMASQ (``Topological material platform for the implementation of Andreev spin qubit") project, a Cascade call project (CUP E13C24001560001) financed by the ``National Quantum Science \& Technology Institute'', PE00000023 (Next Generation EU).

\clearpage
\section*{End Matter}

\emph{Gap scaling with the effective reflection coefficient.}
Here we shall show that the anticrossing between the two lowest positive-energy ABSs at $\phi=2n\pi$, $n\in \mathbb{Z}$ [see Fig.~\ref{fig1:ABS_spectrum_vs_phi}(b)], is controlled by the effective normal-state reflection probability $\mathcal{R}$ of the magnetically doped region. 
\\
\begin{figure}[H]
 \centering
 \includegraphics[width=\linewidth]{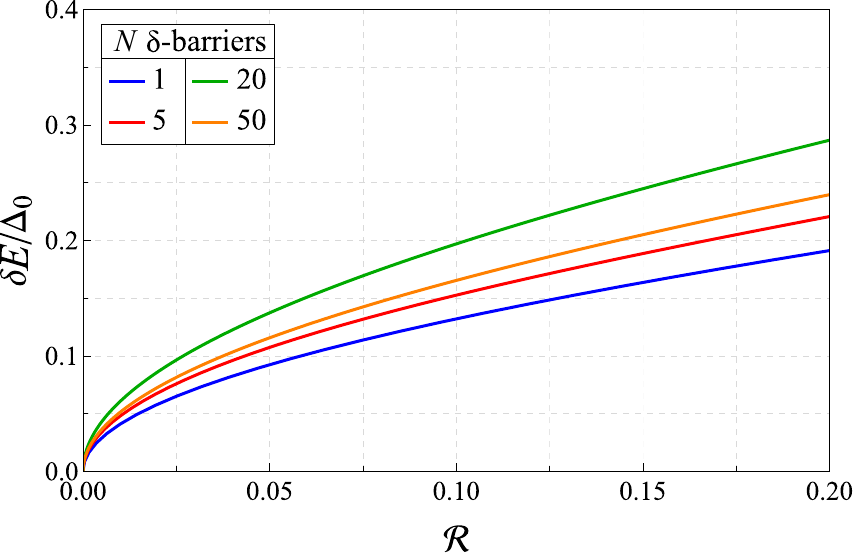}
 \caption{Gap $\delta E=E_2-E_{1_C}$ at $\phi=2\pi$ (in units of $\Delta_0$) in terms of the effective reflection probability $\mathcal{R}$, for $N=1$ (blue), $5$ (red), $20$ (green) and $50$ (orange) $\delta$-barriers, with $\lambda=2$ and $\mu=0$. For $\mathcal{R}\ll1$ all curves follow $\delta E\propto\sqrt{\mathcal{R}}$; the prefactor, and hence the ordering of the curves, depends on the specific disorder realization.}
 \label{fig5}
\end{figure}
\noindent Magnetic doping is modelled by a disordered magnetization $\mathbf{m}(x)$ consisting of a set of $N$ magnetic $\delta$ barriers, characterized by uniformly distributed random orientations and locations within the weak link, while the same dimensionless strength parameter $\mu_{0,N}$ has been assumed for all impurities, for simplicity. For a given $N$~value and disorder configuration, we have computed the energy gap $\delta E=E_2\left(2\pi\right)-E_{1_C}\left(2\pi\right) = E_2\left(0\right) - E_1\left(0\right)$ [see Fig.~\ref{fig1:ABS_spectrum_vs_phi}(b)] as a function of the reflection coefficient $\mathcal{R}\doteq (\mathcal{R}_{E_2}+\mathcal{R}_{-E_2}+\mathcal{R}_{E_1}+\mathcal{R}_{-E_1})/4$, which depends on all quantum interference between backscattering processes.
Figure~\ref{fig5} shows $\delta E$
for four disorder configurations, related to $N=1$, $5$, $20$, $50$ impurities. The strength of each impurity is normalized to $\mu_{0,N}=\mu_0/\sqrt{N}$, so that sets with different $N$ share the same semiclassical limit of resistance. In all cases, for $\mathcal{R}\ll1$, the gap grows as $\delta E \propto \sqrt{\mathcal{R}}$. Such a square-root behavior, which characterizes any disorder realization, implies that the gap is already sizable for weak backscattering: even a small amount of magnetic disorder therefore lifts the degeneracy at $\phi=2n\pi$, $n\in\mathbb{Z}$.

\emph{Non-adiabatic transitions at $\phi=2\pi$.}
In the protocol described in the Main Text, the phase is ramped through $\phi=2\pi$, where the magnetic disorder opens an anticrossing gap $\delta E$ between the two positive-energy levels [see Fig.~\ref{fig1:ABS_spectrum_vs_phi}(b)]. Assuming, e.g., to start at $\phi=0$ with $f_1=0$, the quasiparticle has a finite probability to occupy ABS 2, which depends on the ramp velocity and is given by the Landau--Zener (LZ) formula~\cite{Nori_2010}
\begin{equation} \label{eq:PLZ}
P_{\rm LZ}=\exp\left[-\frac{\pi}{2}\frac{\left|\delta \varepsilon \right|^2}{\tau_0\,\left|d_\phi \left(\delta \varepsilon\right)\right| |\dot \phi|}\right]\quad.
\end{equation}
Here, $\tau_0=\hbar / \Delta_0$ is the characteristic timescale associated to the induced superconducting gap, $\varepsilon =\delta E /\Delta_0$ is the energy gap in units of $\Delta_0$, while $\left|d_\phi \left(\delta \varepsilon\right)\right| |\dot \phi|$ is the rate, at which the ABS level gap $\delta E$ reduces.
To suppress LZ transitions, one can impose a probability threshold $p$ and require $P_{\rm LZ}<p$, which in turn determines an upper bound for $|\dot \phi|$.
In particular, for a linear ramp of total excursion $\Delta\phi$ and duration $\tau_{\rm ramp}$, $\dot\phi=\Delta\phi/\tau_{\rm ramp}$, Eq.~(\ref{eq:PLZ}) yields $\tau_{\rm ramp}\ge \tau_{\rm LZ}$, where
\begin{equation}
\tau_{\rm LZ}=\frac{2}{\pi}\frac{\Delta\phi \, \tau_0\, \left|d_\phi\left(\delta \varepsilon\right)\right|}{\left|\delta \varepsilon\right|^2} \ln{p^{-1}} \quad. 
\end{equation}
Thus, the protocol duration $\delta t$ should fulfill $\tau_{\rm LZ}\le \delta t\ll\tau_{\rm QP}$, with $\tau_{\rm QP}$ the quasiparticle poisoning time.
We numerically evaluate the diabatic slope $|d_\phi \delta E|$ at $\phi=2\pi$ in the clean junction ($\mu_0=0$), where the two levels cross, and $\delta E$ from the gap opened by the magnetic barrier for $\mu_0=0.5$, corresponding to a reflection coefficient $\mathcal{R}=\tanh^2(0.5) \approx 0.2$. For $\Delta_0=0.1$ meV ($\tau_0=6.58$ ps), $p=0.01$ and a ramp of excursion $\Delta\phi=3\pi$ we find $\tau_{\rm LZ}\simeq720$ ps.

\emph{Response to the microwave.}
For a sufficiently weak radiation field, the electromagnetic excitation can be treated within perturbation theory in the linear-response regime. Specifically, applying the Markov limit together with the semiclassical approximation to the Liouville–von Neumann equation for the single-particle density matrix $\rho_{ij}=\langle \gamma^\dagger_j \gamma^{}_i\rangle$, one obtains a set of Boltzmann-like equations for the ABS populations $f_i = \rho_{ii}$ and for the total number $n(\omega,\phi,t)$ of photons absorbed until time $t$. Such equations are governed by time-dependent scattering rates $\mathcal{W}^\pm_{ij}$, whose explicit form depends on the temporal profile of the electromagnetic excitation (see below). In particular, exploiting $\mathcal{W}^-_{ij} = \mathcal{W}^+_{ji}$, one obtains~\cite{HaugKoch_2009}
\begin{equation}\label{eq:BTE}
\frac{dn (\omega,\phi,t)}{dt}
=
\frac{1}{2}\sum_{i,j}
\mathcal{W}^-_{ij}\left(\omega,\phi,t\right)
\left[
f_j\left(\phi,t\right)-f_i\left(\phi,t\right)
\right].
\end{equation}
In the linear-response regime, the variation of the ABS populations induced by the pulse is much smaller than unity, so the populations in Eq.~(\ref{eq:BTE}) can be assumed as constant throughout the excitation process, and equal to their pre-excitation values. Integrating Eq.~(\ref{eq:BTE}) over the entire excitation ($-\infty < t < +\infty$) yields the absorption spectrum $n_{\rm abs}(\omega,\phi)=n(\omega,\phi,+\infty)$ in Eq.~(\ref{eq:n}), where the transition probability $\mathcal{P}^\pm_{ij}\left(\omega,\phi\right)$ from an occupied state $j$ to an empty state $i$ is given by the time integral of the corresponding scattering rate $\mathcal{W}^\pm_{ij}\left(\omega,\phi,t\right)$. 

Let us now specialize our analysis to the case of a Gaussian excitation pulse, taking in Eq.~(\ref{eq:Hprime_compact}) a vector potential 
$A\left(t\right) = A_0 \, G\left(t\right)\, \cos\!\left[\omega\left(t-\bar t\right)\right]\;
$, 
with $G\left(t\right) = \exp[-\left(t-\bar t\right)^2/\left(2\tau_{\rm G}^2\right)]$. Here $A_0$ denotes the amplitude, $\bar t$ the pulse center, $\tau_{\rm G}$ its duration, and $\omega$ its central frequency. Then, the scattering rates acquire the explicit form:
\begin{equation}\label{eq:calW}
\begin{aligned}
\mathcal{W}^\pm_{ij}(\omega,\phi,t)
&= \frac{\sqrt{2\pi}}{\hbar\Delta E}
\left|\frac{\mathrm{e}v_F A_0 G(t)\mathcal{G}_{ij}(\phi)}{2}\right|^2
\\
&\quad\times
\exp\!\left[
-\frac{\bigl(E_i(\phi)-E_j(\phi)\pm\hbar\omega\bigr)^2}
{2\Delta E^2}
\right]\quad,
\end{aligned}
\end{equation}
where $\Delta E = \hbar/(\sqrt{2}\tau_{\rm G})$ is the energy resolution set by the pulse duration $\tau_{\rm G}$.
The transition probabilities $\mathcal{P}^\pm_{ij}\left(\omega,\phi\right)$ can be computed by integrating Eq.~(\ref{eq:calW}) over time, leading to Eq.~(\ref{eq:calP}), where $K = \pi \,\left(\mathrm{e} v_F A_0 \tau_{\rm G}/\hbar\right)^2/2$.
Moreover, in the long-pulse limit ($\tau_{\rm G} \to \infty$) corresponding to vanishing energy broadening ($\Delta E \to 0$) the usual energy-conservation condition is recovered, and the transition probability $\mathcal{P}^\pm_{ij}$ reduces to the expression 
\begin{equation}
\label{eq:calP-bis}
\mathcal{P}^\pm_{ij}\left(\omega,\phi\right) = \tilde{K}\left|\mathcal{G}_{ij}\left(\phi\right)\right|^2\,\delta\left(E_i\left(\phi\right)-E_j\left(\phi\right) \pm \hbar\omega\right).
\end{equation}
where $\tilde{K}=\sqrt{2\pi}K \Delta E$.
Let us now evaluate the absorption spectrum of the two-level ABS system. In this case within the Nambu formalism both indices $i$ and $j$ in Eq.~(\ref{eq:n}) run over the four ABS states $2_C$, $1_C$, $1$, and $2$. As a result, one deals with six inter-ABS absorption transitions compatible with the energy-conservation condition in Eq.~(\ref{eq:calP-bis}), namely $2_C \to 1_C$, $2_C \to 1$, $2_C \to 2$, $1_C \to 1$, $1_C \to 2$, and $1 \to 2$. However, due to the intrinsic redundancy of the Nambu formalism, one has $\mathcal{P}^-_{i\,i_C} = 0$, $\mathcal{P}^-_{ij} = \mathcal{P}^-_{j_C\,i_C}$, and $f_{i_C} = 1-f_i$. Consequently, the absorption spectrum of the two-level ABS system reads
\begin{eqnarray}
\label{eq:n-bis_EM}
n_{\rm abs}(\omega,\phi) 
&=& 
\mathcal{P}^-_{21}(\omega,\phi) \left[f_1(\phi)-f_2(\phi)\right]
\nonumber \\
&+& 
\mathcal{P}^-_{2\,1_C}(\omega,\phi) \left[1-f_1(\phi)-f_2(\phi)\right]
\ ,
\end{eqnarray}
which clearly shows that for a two-level ABS system the only two physically distinct absorption processes correspond to the inter-ABS transitions $1 \to 2$ and $1_C \to 2$. 

If fermion parity is preserved, the populations of the ABSs remain locked to $f_1(\phi)=f_2(\phi)=0$, and the result in Eq.~(\ref{eq:n-bis}) is readily obtained, showing that the linear-absorption spectrum is simply given by the absorption probability associated with the $1_C \to 2$ transition.

In the presence of a strong electromagnetic excitation, the semiclassical treatment considered above is no longer applicable, and a fully quantum mechanical approach is needed. The time evolution of the single-particle density matrix $\rho_{ij}$ is obtained from 
\begin{equation}\label{eq:rho1}
\frac{d\rho_{ij}}{dt}
=
\frac{d\rho_{ij}}{dt}\biggl|_{\rm coh}
+
\frac{d\rho_{ij}}{dt}\biggl|_{\rm inc}
\ .
\end{equation}
where the first coherent term in Eq.~(\ref{eq:rho1}) corresponds to the Liouville-von Neumann equation (describing the ABS system plus its interaction with the electromagnetic excitation). In the ABS basis, it can be expressed as the sum of a single-particle rotation and of an inter-ABS contribution induced by the light-matter interaction Hamiltonian in Eq.~(\ref{eq:Hprime_compact}),
\begin{equation}\label{eq:rho2}
\frac{d\rho_{ij}}{dt}\biggl|_{\rm coh}
=
\frac{1}{i\hbar}\,\left((E_i-E_j) \rho_{ij} + \left[ H', \rho\right]_{ij}\right)\ ,
\end{equation}
where the matrix entries of the first-quantization interaction Hamiltonian in the ABS basis are given by $H'_{ij}(t) = -{\rm e} v_F A(t)\,\mathcal G_{ij}$.
The second term in Eq.~(\ref{eq:rho1}) is the incoherent contribution accounting for energy dissipation and decoherence phenomena. It has been described via the generalized phenomenological $T_1$-$T_2$ model
\begin{equation}\label{eq:rho3}
\frac{d\rho_{ij}}{dt}\biggl|_{\rm inc} = -\Gamma_{ij}\,\left(\rho_{ij}-\rho^\circ_{ij}\right)
\end{equation}
with $\Gamma_{ij} = \delta_{ij} /T_1 + (1-\delta_{ij})/T_2$,
where $T_1$ and $T_2$ are the relaxation and decoherence timescales, respectively. The diagonal reference matrix $\rho^\circ_{ij} =f^\circ_i \delta_{ij}$ is taken within the considered parity sector, meaning that, in the interval $\pi<\phi<3\pi$, its populations are $f^\circ_{1_C}=1$ and $f^\circ_2=0$. The $T_1$ term thus describes the relaxation of the quasiparticle from ABS $2$ to ABS $1_C$, preserving the total population $f_{1_C}+f_2 = 1$. 

\end{document}